\documentclass[12pt,english,floatfix,showkeys,superscriptaddress,aps,prd,preprint]{revtex4}
\usepackage[latin1]{inputenc}
\usepackage[T1]{fontenc}
\usepackage{lmodern}
\usepackage{amsmath}
\usepackage{amssymb}
\usepackage{graphicx}
\usepackage{float}
\usepackage{esint}
\usepackage{dcolumn}
\usepackage{babel}
\usepackage{csquotes}
\usepackage{color}
\usepackage{caption}
\usepackage{subcaption}
\usepackage{slashed}
\usepackage{simplewick}
\usepackage{tikz-feynman}
\usepackage[]{tikz-feynman}
\usepackage{amsmath,latexsym}
\usepackage{ragged2e}

\usepackage{cancel}

\usepackage{orcidlink}

\usepackage{hyperref}
\hypersetup{
    colorlinks,
    citecolor=blue,
    filecolor=green,
    linkcolor=purple,
    urlcolor=red,
}

\usepackage{slashed}

\usepackage{hyperref}
\hypersetup{colorlinks,breaklinks,
			citecolor=[rgb]{0,0.0,1.0},
            urlcolor=[rgb]{0.0,0.0,1.0},
            linkcolor=[rgb]{0,0.5,0.9}}

\begin{document}

\title{Carroll-Field-Jackiw term in the Rarita-Schwinger model at finite temperature}

\author{M. C. Ara\'{u}jo\orcidlink{0009-0009-8703-6092}}
\email{michelangelo.araujo@ufca.edu.br}
\affiliation{Universidade Federal do Cariri, Av. Tenente Raimundo Rocha, \\ 
Cidade Universit\'{a}ria, Juazeiro do Norte, Cear\'{a}, 63048-080, Brazil}
\author{F. A. Brito\orcidlink{0000-0001-9465-6868}}
\email{fabrito@df.ufcg.edu.br}
\affiliation{Departamento de F\'{\i}sica, Universidade Federal de Campina Grande,\\
Caixa Postal 10071, 58429-900, Campina Grande, Para\'{\i}ba, Brazil.}
\affiliation{Unidade Acad\^emica de Matem\'atica, Universidade Federal de Campina Grande,
58429-970, Campina Grande, Para\'{\i}ba, Brazil.}
\author{J. G. Lima\orcidlink{0000-0002-2443-0043}}
\email{grimario.lima@fis.ufal.br}
\affiliation{Departamento de F\'{\i}sica, Universidade Federal de Campina Grande,\\
Caixa Postal 10071, 58429-900, Campina Grande, Para\'{\i}ba, Brazil.}
\author{T. Mariz\orcidlink{0000-0002-3610-2557}}
\email{tmariz@fis.ufal.br}
\affiliation{Instituto de F\'{i}sica, Universidade Federal de Alagoas, Macei\'{o}, Alagoas, 57072-900, Brazil}
\author{A. Yu. Petrov\orcidlink{0000-0003-4516-655X}}
\email{petrov@fisica.ufpb.br}
\affiliation{Departamento de F\'\i sica, Universidade Federal da Para\'{\i}ba,\\
 Caixa Postal 5008, 58051-970, Jo\~ao Pessoa, Para\'\i ba, Brazil}


\begin{abstract}

We investigate radiative generation of the Carroll-Field-Jackiw (CFJ) term in a Lorentz-violating (LV) Rarita-Schwinger QED within the finite temperature scenario. The one-loop vacuum polarization tensor is evaluated using two calculation schemes, namely, a perturbative expansion in powers of the external momentum and Feynman parametrization. In both approaches, the CFJ contribution vanishes at zero temperature, while at finite temperature it is finite and nonzero. In the high-temperature limit, the contribution grows with the temperature as $T^2$, in contrast to the constant behavior found in the usual extended LV QED. We also show that the massless limit of our CFJ term is singular, reflecting the nontrivial gauge symmetry of the free massless Rarita-Schwinger field.

\end{abstract}


\vspace*{-10mm}

\maketitle

\section{Introduction}\label{intro}

Actually, the most well-established framework for investigating possible effects of Lorentz symmetry violation (LSV) is provided by the Standard Model Extension (SME) \cite{Colladay:1996iz,Colladay:1998fq}. Proposed by Colladay and Kosteleck\'{y}, the SME is formulated as an effective field theory whose Lagrangian contains all possible LV terms while preserving the gauge symmetries already present in the Standard Model \cite{Tasson:2014dfa,Will:2014kxa,Hees:2016lyw}. It also provides a comprehensive framework for investigating possible violations of CPT symmetry \cite{Kostelecky:1988zi,Colladay:1996iz,Colladay:1998fq}. In this context, the SME has motivated a wide range of experimental investigations \cite{Link:2002fg,BaBar:2007run,KLOE-2:2013ozx,KLOE:2010yad,D0:2015ycz,LHCb:2016vdl} and has been extensively studied in numerous settings, including neutrino oscillations \cite{MINOS:2008fnv,MINOS:2010kat,Katori:2012pe,MiniBooNE:2011pix}, radiative corrections~\cite{Jackiw:1999yp,Kostelecky:2001jc,Furtado:2014cja,Ferrari:2021eam,Ferrari:2018tps}, supersymmetric models \cite{Farias:2012ed,Lehum:2018tpi,Ferrari:2017rwk,Belich:2015qxa,Colladay:2010tx}, and noncommutative quantum field theory \cite{Carroll:2001ws,Hayakawa:1999yt}.

In general, the SME can be divided into two sectors, namely the minimal and nonminimal sectors \cite{Kostelecky:2009zp,Kostelecky:2018yfa}, characterized by operators with mass dimensions $d\leq4$ and $d>4$, respectively, so that in the last case one faces either higher-derivative terms or non-renormalizable couplings. However, most of the models developed within this framework have been formulated as extensions of spinor QED or its non-Abelian counterpart, whereas scalar QED has mainly been considered within the Higgs sector \cite{Colladay:1996iz,Colladay:1998fq,BaetaScarpelli:2021dhz,Altschul:2022isc,Lehum:2023spy}. It is also worth emphasizing that other extensions of the Standard Model involving curved spacetime have been investigated \cite{Kostelecky:2003fs,Kostelecky:2020hbb}.

In this work, we pursue a different approach to extending the SME by introducing additional fields. The Rarita-Schwinger (RS) theory has attracted considerable phenomenological interest due to its role in the description of gravitinos in the context of supergravity \cite{Freedman:1976py,Das:1976ct,Gates:1983nr}, the modeling of resonant baryons \cite{deJong:1992wm,Pascalutsa:1999zz,Bernard:2003xf}, and scattering processes involving spin-$3/2$ particles \cite{Delgado-Acosta:2009ulg,Antoniadis:2022jjy,Araujo:2024bug}. Some interesting issues related to the tree-level aspects of the RS model can be found also, e.g. in \cite{Andrianopoli:2026idk,Francois:2026asz}.
Investigations of LSV within the RS framework have also been carried out \cite{Gomes:2022btc,Gomes:2023qkj,Gomes:2024qya,Araujo:2025tgy}.
In this paper, we continue these studies, namely, we generalize the radiative generation of the Carroll-Field-Jackiw (CFJ) term by coupling a massive spin-$3/2$ field, described by RS theory \cite{Rarita:1941mf}, to the electromagnetic field in the presence of a LV background field, to the finite temperature scenario, which never has been considered for the RS theory in the LV SME context (we note that some studies of the finite temperature effects for the RS theory outside of the LV SME framework have been performed earlier, see e.g. \cite{Prokhorov:2021bbv}) and study temperature dependence and possible ambiguities of the CFJ term in this case. 

This paper is organized as follows. In Section \ref{seclagranfeynrules}, we present the Lagrangian and the corresponding Feynman rules. In Section \ref{2p}, we calculate the one-loop contribution to the CFJ term in the two-point function at finite temperature. The calculations are performed using both derivative expansion and Feynman parametrization. The Section \ref{conclusion} is our conclusion where we discuss the results obtained in the paper.

\section{Lagrangian and Feynman Rules}\label{seclagranfeynrules}

The Lagrangian describing a spin-$3/2$ field coupled to the electromagnetic field of interest here is given by
\begin{equation}\label{lagrangianinterest}
{\cal L}=\bar{\psi}_{\mu}\frac{i}{2}\{\sigma^{\mu\nu},i\slashed{\cal D}-m-\slashed{b}\gamma_5\}\psi_{\nu},
\end{equation}
where $\sigma^{\mu\nu}=\frac{i}{2}[\gamma^\mu,\gamma^\nu]$ denotes the Dirac sigma matrix, ${\cal D}_\mu=\partial_\mu -ie A_\mu$ is the covariant derivative, and $b^{\mu}$ is a LV background axial vector. It is important to emphasize that the expression above corresponds to a particular case of a more general Lagrangian depending on an arbitrary real parameter $\eta$ (see, e.g., \cite{Pilling:2004cu} and references therein). Here, we consider the case $\eta=-1$, which is the most commonly adopted choice \cite{Pilling:2004cu,Gomes:2022btc} allowing for a simpler structure of the propagator.

From Eq.~\eqref{lagrangianinterest}, we can read off the corresponding Feynman rules. For the fermion propagator, for instance, we have
\begin{equation}
i G^{\mu\nu}(p)=i \frac{\slashed{p}+m}{p^2-m^2}\left(g^{\mu\nu}-\frac{1}{D-1}\gamma^{\mu}\gamma^{\nu}-\frac{D-2}{D-1}\frac{p^{\mu}p^{\nu}}{m^2}-\frac{1}{D-1}\frac{\gamma^{\mu}p^{\nu}-\gamma^{\nu}p^{\mu}}{m}\right),
\end{equation}
where the derivation has been performed in an arbitrary dimension $D$, which will be particularly convenient for the dimensional regularization procedure to be employed in the next section. The presence of the background field $b^{\mu}$ allows for insertions in the propagator of the form $-i b_{\lambda}\gamma^{\mu \lambda \nu}\gamma_5$, while the interaction vertex of the model is given by $ie\gamma^{\mu \lambda \nu}$, with
\begin{equation}
\gamma^{\mu\lambda\nu}=g^{\mu\nu}\gamma^\lambda -g^{\mu\lambda}\gamma^\nu -g^{\nu\lambda}\gamma^\mu +\gamma^\mu\gamma^\lambda\gamma^\nu.
\end{equation}
These propagator and vertex will be employed throughout our calculations. It is worth emphasizing that this propagator displays a very "bad" UV behavior increasing at large values of the momentum; nevertheless, our result for the CFJ term will be finite, similarly to our previous papers \cite{Gomes:2022btc,Gomes:2023qkj,Gomes:2024qya,Araujo:2025tgy}.

\section{Two-point function}\label{2p}

\begin{figure}[t]
	\centering
		\includegraphics[width=0.50\textwidth]{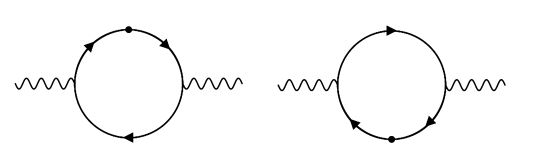}
	\caption{Feynman diagrams for the CFJ contribution to the two-point function.}
    \label{fig1}
\end{figure}

The main object of our study in the paper is the two-point function of the gauge field.
At the first order in the LV vector $b^{\mu}$, two diagrams contribute to the two-point function of the field $A^{\mu}$, as shown in Fig.~\ref{fig1}.  They yield the result that can then be written as
\begin{equation}\label{acaotemp1}
S = \frac{i}{2} \int \frac{d^4k}{(2\pi)^4} \Pi^{\lambda \tau}(k) A_{\lambda}(-k)A_{\tau}(k),
\end{equation}
where
\begin{equation}\label{vacuum_polar_tensor}
    \Pi^{\lambda \tau}(k) =\Pi_1^{\lambda\tau}(k)+\Pi_2^{\lambda\tau}(k),
\end{equation}
with
\begin{subequations}\label{twomin}
\begin{eqnarray}
\Pi_1^{\lambda\tau}(k) &=& e^{2}\,\text{tr}\int\frac{d^4p}{(2\pi)^4}
\gamma^{\mu\lambda\nu} G_{\nu\alpha}(p) b_\kappa\gamma^{\alpha\kappa\beta}\gamma_5 G_{\beta\rho}(p) \gamma^{\rho\tau\sigma} 
G_{\sigma\mu}(p+k),\label{twomin1}\\ 
\Pi_2^{\lambda\tau}(k) &=& e^{2}\,\text{tr}\int\frac{d^4p}{(2\pi)^4}
\gamma^{\mu\lambda\nu} G_{\nu\rho}(p) \gamma^{\rho\tau\sigma} G_{\sigma\alpha}(p+k) b_\kappa\gamma^{\alpha\kappa\beta}\gamma_5 
G_{\beta\mu}(p+k).\label{twomin2}
\end{eqnarray}
\end{subequations}
Note that $\Pi_2^{\lambda\tau}(k) \overset{p\to p-k}{=} \Pi_1^{\tau\lambda}(-k)$, i.e., after the change of variables $p_\mu\to p_\mu-k_\mu$, Eq.~(\ref{twomin2}) is converted to Eq.~(\ref{twomin1}) and vice versa.

In what follows, Eq.~\eqref{vacuum_polar_tensor} will be evaluated using two distinct approaches: first, via the derivative expansion, and then, via Feynman parametrization.

\subsection{Derivative expansion}


We begin this subsection by expanding Eq.~\eqref{vacuum_polar_tensor} up to the first order in the external momentum $k^\mu$. This allows us to write
\begin{equation}\label{PIlambtaucfjabc}
\Pi^{\lambda \tau}_{\text{CFJ}}(k) = \Pi^{\lambda \tau}_{1a}(k)+\Pi^{\lambda \tau}_{2a}(k)+\Pi^{\lambda \tau}_{2b}(k),
\end{equation}
with
\begin{subequations}
\label{subtwomin1T}
\begin{eqnarray}
\Pi_{1a}^{\lambda\tau} &=& e^{2}\,\text{tr}\int\frac{d^4p}{(2\pi)^4}
\gamma^{\mu\lambda\nu} G_{\nu\alpha}(p) b_\kappa\gamma^{\alpha\kappa\beta}\gamma_5 G_{\beta\rho}(p) \gamma^{\rho\tau\sigma} 
G_{\sigma\mu}(p,k),\\
\Pi_{2a}^{\lambda\tau} &=& e^{2}\,\text{tr}\int\frac{d^4p}{(2\pi)^4}
\gamma^{\mu\lambda\nu} G_{\nu\rho}(p) \gamma^{\rho\tau\sigma} G_{\sigma\alpha}(p,k) b_\kappa\gamma^{\alpha\kappa\beta}\gamma_5 
G_{\beta\mu}(p),\\
\Pi_{2b}^{\lambda\tau} &=& e^{2}\,\text{tr}\int\frac{d^4p}{(2\pi)^4}
\gamma^{\mu\lambda\nu} G_{\nu\rho}(p) \gamma^{\rho\tau\sigma} G_{\sigma\alpha}(p) b_\kappa\gamma^{\alpha\kappa\beta}\gamma_5 G_{\beta\mu}(p,k),
\end{eqnarray}
\end{subequations}
and
\begin{eqnarray}
\label{expdG}
G^{\mu\nu}(p,k) &=& 
-\frac{1}{\slashed{p}-m}\slashed{k}\frac{1}{\slashed{p}-m}(g^{\mu\nu}-\frac{1}{D-1}\gamma^{\mu}\gamma^{\nu}-\frac{D-2}{D-1}\frac{
p^{\mu}p^{\nu}}{m^2}-\frac{1}{D-1}\frac{\gamma^{\mu}p^{\nu}-\gamma^{\nu}p^{\mu}}{m})\nonumber\\ 
&& -\frac{1}{\slashed{p}-m}
\left(\frac{D-2}{D-1}\frac{p^{\mu}k^{\nu}+p^{\nu}k^{\mu}}{m^2}+\frac{1}{D-1}\frac{\gamma^{\mu}k^{\nu}-\gamma^{\nu}k^{\mu}}{m}
\right).
\end{eqnarray}
Note that we have retained only the linear terms in $k^{\mu}$, as is sufficient to obtain a CFJ contribution. This is why we have included the corresponding subscript in Eq.~\eqref{PIlambtaucfjabc}.


In order to properly evaluate the traces in Eq.~\eqref{subtwomin1T}, we employ the 't Hooft-Veltman prescription \cite{tHooft:1972tcz}. In addition, we use the dimensional regularization, which consists in extending spacetime from $4$ to $D$ dimensions. Thus, considering the decomposition $p^\mu=\bar p^\mu+(p\cdot u) u^\mu$, where $\bar p^\mu=(0,\vec p)$ and $u^\mu=(1,0,0,0)$, we can write
\begin{eqnarray}
\Pi^{\lambda\tau}_{\text{CFJ}} &=& \int\frac{dp_0}{2\pi}\mu^{3-d}\int\frac{d^d\bar p}{(2\pi)^d} \frac{\Lambda^{\lambda \tau}}{d^3 m^2((p\cdot u)^2+\bar p^2-m^2)^3},
\end{eqnarray}
with
\begin{eqnarray}
\Lambda^{\lambda \tau} &=& 12ie^2 \epsilon^{\lambda\tau\mu\nu}b_\mu k_\nu (d (m^2-(p\cdot u)^2) ((((d-7) d+4) d +22) m^2+2 ((2 d-7) d+9) (p\cdot u)^2)\nonumber\\
&&+\bar p^2 (-((d (((d-15) d+38) d+16)-124) m^2) -4 (d-1) ((2 d-7) d+9) (p\cdot u)^2)\nonumber\\
&&-2 (d-2) ((2 d-7) d+9) \bar p^4) +16ie^2 (u^\lambda \epsilon^{\beta\tau\mu\nu}+u^\tau \epsilon^{\lambda\beta\mu\nu}+u^\nu \epsilon^{\lambda\tau\mu\beta}) u_\beta b_\mu k_\nu \nonumber\\
&&\times(d (p\cdot u)^2-\bar p^2)((((d-5) d-3) d+31) m^2 +((2 d-7) d+9) (p\cdot u)^2 \nonumber\\
&&+((2 d-7) d+9) \bar p^2).
\end{eqnarray}
Above, we have also used the substitution $\bar p^\mu \bar p^\nu=\frac{\bar p^2}{d}(g^{\mu\nu}-u^\mu u^\nu)$ and set $D=d+1$.


Now, decomposing the background vector as $b^\mu=\bar b^\mu+(b\cdot u)u^\mu$ and carrying out the integration over $\bar p$, we obtain
\begin{eqnarray}\label{Pi2}
\Pi^{\lambda\tau}_{\text{CFJ}} &=& \int\frac{dp_0}{2\pi} \frac{2^{-d} \pi^{-\frac{d}{2}} \mu^{3-d} i^{1-d}e^2 \Gamma\left(-\frac{d}{2}\right)}{d m^2} \epsilon^{\lambda\tau\mu\nu}\bar b_\mu k_\nu \nonumber\\
&&\times\left[\frac{4 (d-1) ((2 d-7) d+9)}{((p\cdot u)^2-m^2)^{1-\frac{d}{2}}} -\frac{(d (((d-6) d-9) d+98)-156) (d-2)m^2}{((p\cdot u)^2-m^2)^{2-\frac{d}{2}}} \right. \nonumber\\
&&\left.-\frac{(d-4) (d-2) ((d-5) (d+2) d+40) m^4}{((p\cdot u)^2-m^2)^{3-\frac{d}{2}}}\right],
\end{eqnarray}
where we have used the identity
\begin{equation}
g^{\alpha\beta}\epsilon^{\lambda\tau\mu\nu}-g^{\alpha\lambda}\epsilon^{\beta\tau\mu\nu}-g^{\alpha\tau}\epsilon^{\lambda\beta\mu\nu}-g^{\alpha\mu}\epsilon^{\lambda\tau\beta\nu}-g^{\alpha\nu}\epsilon^{\lambda\tau\mu\beta}=0,
\end{equation}
or, equivalently, upon contracting with $u_\alpha$, $u_\beta$, $b_\mu$, and $k_\nu$,
\begin{eqnarray}
\left(u^\lambda\epsilon^{\beta\tau\mu\nu}+u^\tau\epsilon^{\lambda\beta\mu\nu}+u^\nu\epsilon^{\lambda\tau\mu\beta}\right)u_\beta b_\mu k_\nu
&=& u^2\epsilon^{\lambda\tau\mu\nu}b_\mu k_\nu - u^\mu\epsilon^{\lambda\tau\beta\nu}u_\beta b_\mu k_\nu \nonumber\\
&=& \epsilon^{\lambda\tau\mu\nu}\bar b_\mu k_\nu.
\end{eqnarray}
As expected, integrating over $p_0$ yields $\Pi^{\lambda\tau}_{\text{CFJ}} = 0$.

The finite-temperature behavior of expression~(\ref{Pi2}) can be evaluated using the Matsubara formalism, where we perform the Wick rotation so that $(p \cdot u)=p_0 \to i p_0$, $dp_0 \to i dp_0$, and then assume the zero component of the momentum to be discrete, hence the integral over $p_0$ is converted to a sum, $\int \frac{dp_0}{2\pi} \rightarrow \frac{1}{\beta} \sum\limits_n$, with $p_0 = \left(n + \tfrac{1}{2}\right) \tfrac{2\pi}{\beta}$ denoting the corresponding fermionic Matsubara frequencies and $\beta=1/T$ the inverse of the temperature $T$ (we use units in which the Boltzmann constant $k_{B}$ is set to unity). Thus, we can write
\begin{eqnarray}\label{Pi3}
\Pi^{\lambda\tau}_{CFJ}(k,\beta) &=& \frac{mi}{2\pi\xi}\sum_n \frac{2^{-d} \pi^{-\frac{d}{2}} \mu^{3-d} i^{1-d}e^2 \Gamma\left(-\frac{d}{2}\right)}{m^2 d} \Theta_n(\xi)  \epsilon^{\lambda\tau\mu\nu}\bar b_\mu k_\nu,
\end{eqnarray}
with
\begin{eqnarray}
     \Theta_n(\xi) = && \frac{4 (d-1) ((2 d-7) d+9)}{(-m^2/\xi^2)^{1-\frac{d}{2}}((n+1/2)^2+\xi^2)^{1-\frac{d}{2}}} -\frac{(d (((d-6) d-9) d+98)-156) (d-2)m^2}{(-m^2/\xi^2)^{2-\frac{d}{2}}((n+1/2)^2+\xi^2)^{2-\frac{d}{2}}} \nonumber\\
     &&-\frac{(d-4) (d-2) ((d-5) (d+2) d+40) m^4}{(-m^2/\xi^2)^{3-\frac{d}{2}}((n+1/2)^2+\xi^2)^{3-\frac{d}{2}}},
\end{eqnarray}
where we have also defined the massless quantity $\xi = m \beta/2\pi$.

The sum in Eq.~\eqref{Pi3} can be evaluated using the expression proved by Ford \cite{Ford:1979ds}:
\begin{eqnarray}\label{sum}
\sum_n\frac{1}{[(n+b)^2+a^2]^{\lambda}}&=&\frac{\sqrt{\pi}\Gamma(\lambda - 1/2)}{\Gamma(\lambda)(a^2)^{\lambda-1/2}}+ 4\sin(\pi \lambda) f_\lambda (a,b),
\end{eqnarray}
where
\begin{eqnarray}\label{intsum}
f_\lambda(a,b)= \int\limits_{|a|}^{\infty} \frac{dz}{(z^2-a^2)^\lambda} \text{Re} \left( \frac{1}{e^{2\pi(z+ib)}-1} \right)
\end{eqnarray}
is a function valid for $\text{Re } [\lambda] < 1$, aside from the poles at $\lambda = 1/2, -1/2, -3/2, \cdots.$ It is also important to note that the recurrence relation for the function $f_{\lambda}$ \cite{Ford:1979ds}:
\begin{eqnarray}\label{rr}
f_{\lambda -1}(a,b)=\!-\frac{1}{2a^2}\frac{2\lambda-5}{\lambda-2}f_{\lambda-2}(a,b)-\frac{1}{4a^2}\frac{1}{(\lambda-3)(\lambda-2)}\frac{\partial^2}{\partial b^2}f_{\lambda-3}(a,b),
\end{eqnarray}
allows us to deal with values of $\lambda$ outside the range of validity of the function $f_\lambda(a,b)$. Taking the above comments into account, in the limit $d \to 3$, we obtain 
\begin{equation}\label{PiCFJ}
\Pi^{\lambda\tau}_{CFJ}(k,\beta) = \frac{4T^2e^2}{9m^2}F(\xi) \epsilon^{\lambda\tau\mu\nu}\bar b_\mu k_\nu,
\end{equation}
with
\begin{eqnarray}\label{F}
F(\xi) &=& \int_{|\xi|}^{\infty} dz \frac{1}{\sqrt{(z-\xi ) (\xi +z)}} (1-\tanh (\pi  z)) \mathrm{sech}^2(\pi  z) \nonumber\\
&&\times (-5\pi^2 \xi^4+\xi^2 (5 \pi^2 z^2-6) +(5 \pi^2 \xi^4-\xi^2 (5 \pi^2 z^2+6)+12 z^2) \nonumber\\
&&\times \cosh(2 \pi z) +12 z^2+5 \pi^2 \xi^2 (\xi -z)(\xi +z) \sinh(2 \pi z)).
\end{eqnarray}

\begin{figure}[t]
	\centering
		\includegraphics[width=0.6\textwidth]{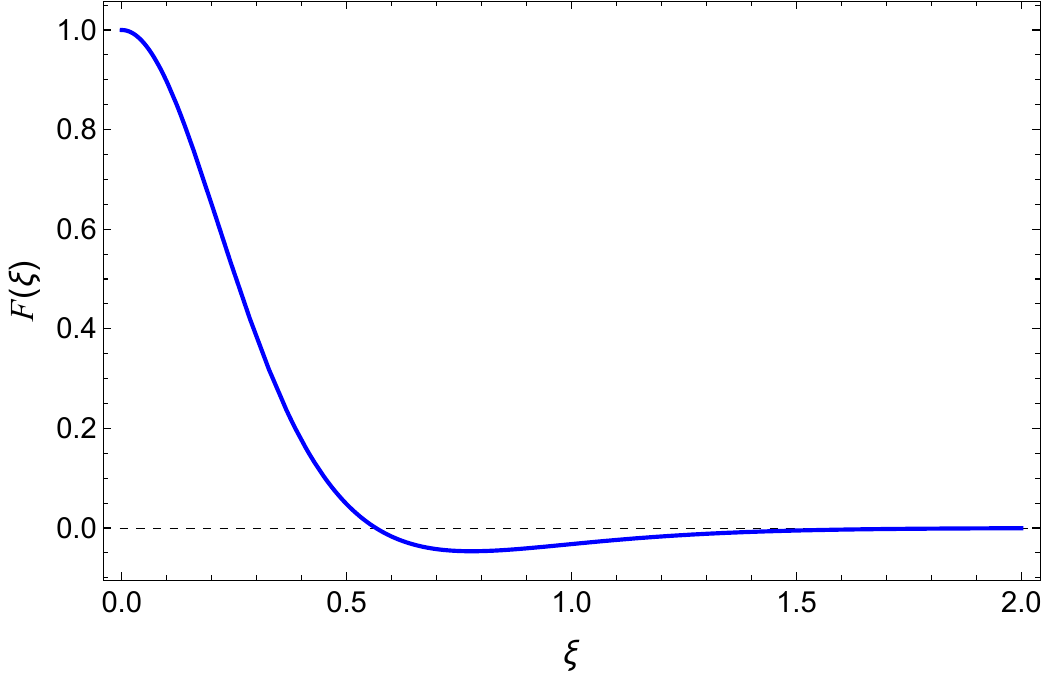}
	\caption{Function $F(\xi)$ as a function of  dimensionless temperature parameter $\xi$.}
    \label{FF}
\end{figure}

Fig.~\ref{FF} shows the behavior of $F$ as a function of $\xi$. As we can see, in the zero-temperature limit ($\xi \to \infty$), where $F \to 0$, the CFJ contribution vanishes, as it occurs in the zero-temperature case within this regularization scheme, cf. \cite{Gomes:2023qkj}. On the other hand, in the high-temperature limit ($\xi \to 0$), where $F \to 1$, we obtain a result proportional to the square of the temperature. This represents a remarkable distinction from the CFJ contribution involving only spin-$1/2$ fields (extended QED), for which the result is a constant~\cite{Assuncao:2016fko}. We also emphasize that our result in Eq.~(\ref{PiCFJ}) is finite throughout the entire range of validity of $\xi$, as can be inferred from the plot in Fig.~\ref{FF}.

\subsection{Feynman parametrization}


In this subsection, we turn our attention once again to Eq.~\eqref{vacuum_polar_tensor}, which we will evaluate using the Feynman parametrization method. In this regard, after evaluating the trace in Eq.~\eqref{twomin}, we obtain
\begin{eqnarray}\label{PiAlambtaudimnsreg}
\Pi_{A}^{\lambda\tau} &=& \mu^{4-D}\int\frac{d^D p}{(2\pi)^D} \frac{N_{A}^{\lambda\tau}(p,k)}{(p^2-m^2)^{B}((p+k)^2-m^2)^{A}}
\end{eqnarray}
with
\begin{eqnarray}
N_A^{\lambda\tau}(p,k) &=& N_{Aa}\,\epsilon^{\lambda\tau\mu\nu}k_\mu p_\nu+
N_{Ab}\,\epsilon^{\lambda\tau\mu\nu}b_\mu k_\nu+
N_{Ac}\,\epsilon^{\lambda\tau\mu\nu}b_\mu p_\nu+
N_{Ad}\,\epsilon^{\lambda\kappa\mu\nu}p^\tau b_\kappa k_\mu p_\nu\nonumber\\
&&+
N_{Ae}\,\epsilon^{\lambda\kappa\mu\nu}k^\tau b_\kappa k_\mu p_\nu+
N_{Af}\,\epsilon^{\tau\kappa\mu\nu}p^\lambda b_\kappa k_\mu p_\nu+
N_{Ag}\,\epsilon^{\tau\kappa\mu\nu}k^\lambda b_\kappa k_\mu p_\nu.
\end{eqnarray}
Above, $B=A+1$ for $A=1$ and $B=A-1$ for $A=2$, with $A=1,2$. Note that we have again employed the dimensional regularization. In addition, the coefficients $N_{A \bar{A}}$ ($\bar{A} = a, b, c, \dots$) will not be written explicitly here for a clearer presentation of the results.

Now, note that Eq.~\eqref{PiAlambtaudimnsreg} is not gauge invariant. In fact,
\begin{eqnarray}
k_\lambda\Pi_A^{\lambda\tau} &=& \mu^{4-D}\int\frac{d^D p}{(2\pi)^D} \frac{N_{Ah}\, \epsilon^{\lambda\tau\mu\nu}k_\lambda b_\mu p_\nu}{(p^2-m^2)^B((p+k)^2-m^2)^A} ,
\end{eqnarray}
where
\begin{equation}
N_{2h}=-\frac{(p+k)^2-m^2}{p^2-m^2}N_{1h}.
\end{equation}
This proportionality condition between $N_{2h}$ and $N_{1h}$ is of particular importance, as it guarantees the gauge invariance of our polarization tensor. In this regard, we can write
\begin{eqnarray}
\Pi^{\lambda\tau} = \widetilde\Pi_1^{\lambda\tau}+
\widetilde\Pi_2^{\lambda\tau}
\end{eqnarray}
where
\begin{eqnarray}\label{gi1}
\widetilde\Pi_A^{\lambda\tau} = \Pi_A^{\lambda\tau} - \mu^{4-D}\int\frac{d^D p}{(2\pi)^D} \frac{N_{Ah}\, \epsilon^{\lambda\tau\mu\nu}b_\mu p_\nu}{(p^2-m^2)^B((p+k)^2-m^2)^A},
\end{eqnarray}
so that $k_\lambda\Pi^{\lambda\tau} = 0$, as expected.

Introducing the Feynman parameter $x$ and applying the decomposition $p^\mu=\bar p^\mu+(p\cdot u) u^\mu$, we obtain
\begin{equation}\label{Pilambtaufeynmanpara}
\Pi^{\lambda\tau} = \int_0^1 dx\int\frac{dp_0}{2\pi}\mu^{3-d}\int\frac{d^d\bar p}{(2\pi)^d} \frac{2x\tilde N_1^{\lambda\tau}(q,k)+2(1-x)\tilde N_2^{\lambda\tau}(q,k)}{((p\cdot u)^2+\bar p^2-M^2)^3},
\end{equation}
with
\begin{eqnarray}
\tilde N_A^{\lambda\tau}(q,k) &=& 
(\tilde N_{Aa}\,\epsilon^{\lambda\tau\mu\nu}+
\tilde N_{Ab}\,u^\lambda\epsilon^{\beta\tau\mu\nu}u_\beta+
\tilde N_{Ac}\,u^\tau\epsilon^{\lambda\beta\mu\nu}u_\beta+
\tilde N_{Ad}\,u^\nu\epsilon^{\lambda\tau\mu\beta}u_\beta \nonumber\\
&&+\tilde N_{Ae}\,k^\lambda\epsilon^{\beta\tau\mu\nu}u_\beta+
\tilde N_{Af}\,k^\tau\epsilon^{\lambda\beta\mu\nu}u_\beta+
\tilde N_{Ag}\,u^\mu\epsilon^{\lambda\tau\beta\nu}u_\beta)b_\mu k_\nu.
\end{eqnarray}
We have also defined $q_\mu = p_\mu-k_\mu(1-x)$ and $M^2 = m^2-x(1-x)k^2$. Once again, we omit the explicit form of the coefficients $\tilde{N}_{A \bar{A}}$ for a clearer presentation of the results. Thus, carrying out the integration over $\bar p$ and then over $p_0$, in the limit $d \to 3$, we obtain
\begin{eqnarray}
\Pi^{\lambda\tau} &=& -\frac{e^2}{81\pi^2\epsilon'm^4}(40m^2k^2-8k^4)\epsilon^{\lambda\tau\mu\nu}b_\mu k_\nu -\frac{e^2}{81\pi^2m^4}\left[\frac{230 k^2 m^2-91 k^4+282 m^4}{6}\right. \nonumber\\
&&\left.-\frac{8 k^6-56 k^4 m^2+64 k^2 m^4+188 m^6}{\sqrt{k^2 \left(4 m^2-k^2\right)}}\cot ^{-1}(\sqrt{4 m^2k^{-2}-1})\right]\epsilon^{\lambda\tau\mu\nu}b_\mu k_\nu.
\end{eqnarray}
where the integration over $x$ has also been carried out and we have defined $\frac{1}{\epsilon'} = \frac{1}{\epsilon}-\ln \frac{m}{\mu'} $, with $\mu'^{\, 2} = 4\pi \mu^2e^{-\gamma}$. The result we have just obtained is of order $k^2/m^2$ for $k^2 \ll m^2$. This is not surprising, since terms linear in $k^{\mu}$ are not expected at zero temperature, in agreement with the previous subsection.

The finite-temperature behavior of expression~\eqref{Pilambtaufeynmanpara} can again be investigated using the Matsubara formalism. The procedure to be followed is very similar to that employed in the previous subsection. Thus, for $k^2 \ll m^2$, we obtain
\begin{eqnarray}
\Pi^{\lambda\tau} &=& \frac{4T^2e^2}{9m^2}\int_0^1 dx \int_{|\xi|}^{\infty} dz \frac{1}{\sqrt{(z-\xi ) (\xi +z)}} (1-\tanh (\pi  z)) [(1-2 x) (12 z^2-17 \xi ^2) \epsilon^{\lambda\tau\mu\nu}b_\mu k_\nu \nonumber\\
&&-\text{sech}^2(\pi  z) (5 \pi ^2 \xi ^4+6 \xi ^2-(5 \pi ^2 \xi ^2+12) z^2+(-5 \pi ^2 \xi ^4+6 \xi ^2+(5 \pi ^2 \xi ^2-12) z^2) \nonumber\\
&&\times \cosh (2 \pi  z) +5 \pi ^2 \xi ^2 (\xi +z) (z-\xi ) \sinh (2 \pi  z)) \epsilon^{\lambda\tau\mu\nu}\bar b_\mu k_\nu] + {\cal O}\left(\frac{k^2}{m^2}\right).
\end{eqnarray}
where the linear term corresponds precisely to the CFJ contribution. In fact, carrying out the integration over $x$, we can write
\begin{equation}
\Pi^{\lambda\tau}_{CFJ}(k,\beta) = \frac{4T^2e^2}{9m^2}F(\xi) \epsilon^{\lambda\tau\mu\nu}\bar b_\mu k_\nu,
\end{equation}
where $F(\xi)$ is the temperature-dependent function given in Eq.~\eqref{F}, as expected. We note that the $T^2$ dependence can be treated as a certain reminiscence of the result found in \cite{Assuncao:2018jkq} for the four-dimensional gravitational Chern-Simons term, however, in our case the result is not a pure $T^2$ dependence but a $T^2F(\xi)$ dependence which tends to $T^2$ only in the high temperature limit where $F(\xi)\to 1$.

\section{Conclusion}\label{conclusion}

In this paper, we investigated the effect of temperature for the radiative generation of the CFJ term in a LV Rarita-Schwinger theory. By coupling the electromagnetic field to the RS vector-spinor, we evaluate the vacuum polarization tensor with a single propagator insertion induced by the background field $b^{\mu}$, which is responsible for LSV. We carried out this calculation using two different approaches. First, we adopt a perturbative approach in which the two-point function is directly expanded up to the first order in the external momentum $k^{\mu}$. As it occurs within the chosen regularization scheme, the CFJ contribution vanishes at zero temperature. This result is consistent with the fact that, in the extended QED framework with $b^{\mu}$ as the unique LV background, the 't Hooft-Veltman prescription, also employed here, ensures gauge invariance of the perturbative contribution at the Lagrangian level, thereby requiring the CFJ contribution to vanish \cite{Altschul:2003ce}. It is worth emphasizing that, at finite temperature, the result is finite and nonzero. Nevertheless, the zero-temperature limit is recovered.

We also emphasized two important features of our result for $T\neq 0$. First, in the high-temperature limit, the CFJ contribution scales as $T^2$. This behavior differs significantly from that of extended QED, where the CFJ contribution approaches a constant in this regime~\cite{Assuncao:2016fko}. Second, the massless limit cannot be obtained directly from our result. Indeed, this limit is not smooth, as $\Pi^{\lambda\tau}_{CFJ}(k,\beta)$ diverges as $m\to 0$. This is not unexpected, since the massless RS field possesses an intrinsic gauge invariance that requires the introduction of a gauge-fixing Lagrangian, which directly modifies the fermion propagator \cite{Gomes:2022btc,Gomes:2024qya,Araujo:2025tgy} and may strongly affect the results. The massless limit of our theory will be investigated in a future work.

We subsequently evaluated the two-point function using Feynman parametrization, which allows us to calculate the complete polarization tensor. The divergent and finite parts are written explicitly, enabling an analysis in the regime $k^2\ll m^2$. As expected, no CFJ contribution is found at $T=0$. At finite temperature, however, the result obtained through the perturbative expansion is recovered.

\section*{Acknowledgments}
\hspace{0.5cm} MCA would like to thank Funda\c{c}\~{a}o Cearense de Apoio ao Desenvolvimento Cient\'{i}fico e Tecnol\'{o}gico (FUNCAP) under process No. DC3-0235-00076.01.00/24, and Conselho Nacional de Desenvolvimento Cient\'{i}fico  e Tecnol\'{o}gico - Brasil (CNPq) under process No. 304145/2025-4 for financial support. JGL would like to thank the Coordena\c{c}\~{a}o de Aperfei\c{c}oamento de Pessoal de N\'{i}vel Superior (CAPES) - Finance Code 001. TM would like to thank the FAPEAL project No. E:60030.0000002341/2022 and CNPq project No. 316499/2021-8 for financial support. The work of A. Yu. P. was partially supported by the Conselho Nacional de Desenvolvimento Cient\'ifico e Tecnol\'ogico (CNPq),  Grant No.~303777/2023-0.   

\vspace{0.5cm}

{\bf Data availability statement:} No Data associated in the manuscript.

\appendix

\global\long\def\link#1#2{\href{http://eudml.org/#1}{#2}}
 \global\long\def\doi#1#2{\href{http://dx.doi.org/#1}{#2}}
 \global\long\def\arXiv#1#2{\href{http://arxiv.org/abs/#1}{arXiv:#1 [#2]}}
 \global\long\def\arXivOld#1{\href{http://arxiv.org/abs/#1}{arXiv:#1}}

\bibliographystyle{unsrt}
\bibliography{references}





\end{document}